\documentclass[aps,english,prb,twocolumn,reprint,superscriptaddress,nobibnotes]{revtex4}
\usepackage{graphicx}
\usepackage[left]{lineno}
\usepackage{gensymb}
\usepackage{amsmath}

\makeatletter
\def\p@figure{}
\makeatother

\usepackage[version=4]{mhchem}

\begin{document}

\title{Surface Doping Driven Electronic Modulation and Charge Transfer in P3HT/Biphenylene Hybrid Heterostructures}

\author{Ali Kumralba{\c{s}}}
\thanks{C.{\c{C}}. and A.K. are co-first authors and contributed equally.}
\affiliation{Faculty of Engineering and Natural Sciences, Sabanci University, Istanbul, 34956 Turkey.}

\author{Can {\c{C}}oruh}
\thanks{C.{\c{C}}. and A.K. are co-first authors and contributed equally.}
\affiliation{Faculty of Engineering and Natural Sciences, Sabanci University, Istanbul, 34956 Turkey.}

\author{Somayyeh Alidoust}
\affiliation{Faculty of Engineering and Natural Sciences, Sabanci University, Istanbul, 34956 Turkey.}

\author{V. Ongun {\"O}z{\c{c}}elik}
\email{ongun.ozcelik@sabanciuniv.edu}
\affiliation{Faculty of Engineering and Natural Sciences, Sabanci University, Istanbul, 34956 Turkey.}
\affiliation{Materials Science and Nano Engineering Program, Sabanci University, Istanbul, 34956 Turkey.}

\begin{abstract}

Hybrid heterostructures provide a promising approach to controlling charge transfer and tailoring the electronic properties of conjugated polymers for photovoltaic applications. In this work, density functional theory calculations are used to examine the effects of alkali-metal and halogen functionalization on poly(3-hexylthiophene) (P3HT) / carbon biphenylene network (CBPN) heterostructures. The results show that alkali metals donate electrons to P3HT, giving rise to n-type behavior, while halogens withdraw electrons and promote p-type character. Among the investigated elements, Li produces the strongest charge donation, whereas F exhibits the strongest adsorption among the halogens. Calculations with multiple functionalizing atoms reveal different responses to increasing coverage such that charge donation per Li atom decreases, while F maintains a nearly constant charge withdrawal of approximately 0.6 e per atom. A particularly important finding is that doping can significantly modify charge redistribution across the P3HT/CBPN interface. Li functionalization leads to a total charge donation of approximately 0.9 e, with about 0.3 e transferred to the CBPN layer per atom. This additional pathway for interfacial charge transfer is absent in the pristine heterostructure and could promote charge separation and transport across the interface, with potential benefits for photovoltaic performance. In contrast, F-induced charge withdrawal takes place almost entirely within the P3HT layer. Band structure and projected density of states calculations further reveal how functionalization modifies the electronic structure of these systems. Overall, the results highlight the role of atomic doping in controlling interfacial charge transfer and suggest a route for tailoring charge redistribution in polymer-based heterostructures for photovoltaic and optoelectronic applications.

\end{abstract}

\maketitle

\newpage

\section{Introduction}
Photovoltaic (PV) cells, which convert solar energy into electricity, have emerged as one of the  promising clean energy technologies where solar cells are classified into three generations based on their materials and device structures.\cite{NREL,en15051823} First-generation solar cells, such as silicon-based and multi-junction cells, can achieve high power conversion efficiencies; however, multi-junction cells are expensive and are therefore mainly limited to specialized applications such as space technologies and concentrator photovoltaics.\cite{Philipps2014} Second-generation thin-film technologies, including CdTe and CIGS, offer lower production costs while maintaining good efficiencies.\cite{NREL,en15051823} Third-generation solar cells include emerging technologies such as perovskite, dye-sensitized, quantum dot, and organic photovoltaic (OPV) cells.\cite{NREL,en15051823} OPV cells utilize organic semiconductor materials, including small molecules and conjugated polymers, as active layers for light absorption and charge transport. These materials enable lightweight, flexible, and low-cost solar cell fabrication through solution-based processing techniques. In addition to their mechanical flexibility, OPVs offer advantages such as tunable optical properties and compatibility with large area device production, making them promising candidates for the next-generation photovoltaic applications.\cite{dambhare2021solar}

The fundamental working mechanism of OPVs relies on the efficient charge transfer between the organic semiconductor and the acceptor layers where the electrons in the donor are excited by solar radiation and transferred to the acceptor.\cite{Liu2011} Organic semiconductors with high charge-carrier mobilities, reaching values above 1~cm$^2$V$^{-1}$s$^{-1}$ are commonly employed in these devices.\cite{fratini2020charge} Among them, conjugated polymers have attracted considerable attention due to their tunable electronic properties and solution-processability.\cite{fratini2020charge} P3HT (poly(3-hexylthiophene-2,5-diyl)) is one of the most extensively studied conjugated polymers for OPV applications because of its favorable combination of optoelectronic performance, good film-forming ability, relatively simple synthesis, and compatibility with scalable solution-processing techniques. In addition, P3HT exhibits a hole mobility exceeding 0.1~cm$^2$V$^{-1}$s$^{-1}$, a conjugated $\pi$-electron backbone that facilitates charge delocalization, and an absorption edge near 650~nm, which overlaps well with the solar spectrum.\cite{Berger2018, Nawaz2017} 

\begin{figure*}
	\includegraphics[width=145mm]{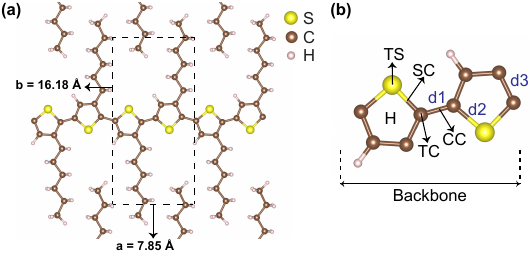}
	\caption{Structural and electronic properties of pristine P3HT: a) Periodic structure of P3HT monolayer with lattice parameters $a = 7.85$~\AA\ and $b = 16.18$~\AA. Yellow, brown, and pink spheres represent S, C, and H atoms, respectively. b) Five considered adsorption sites for alkali metal and halogen functionalizing atoms positioned above the P3HT monolayer surface: H-Hollow, TS-Top of S, SC-S-C Bridge, TC-Top of C, and CC-C-C Bridge. The characteristic bond lengths are $d_1 = 1.445$~\AA\ (inter-ring C-C bridge), $d_2 = 1.741$~\AA\ (C-S bond), and $d_3 = 1.414$~\AA\ ($\beta$--$\beta$' C-C bond within the thiophene ring).}
	\label{fig:Fig1}
\end{figure*}

In its pristine form, as shown in Fig.~\ref{fig:Fig1}, P3HT based solar cells exhibit relatively low power conversion efficiency due to limited exciton dissociation and inefficient charge separation.\cite{10.1039/c4cs00227j} Since excitons generated in P3HT have short diffusion lengths and strong binding energies, most recombination occurs before charge carriers can be effectively extracted. The first strategy to overcome this limitation is doping, which can be used to modify the electronic properties of P3HT by increasing charge carrier concentration and improving conductivity. The removal of electrons from the material's highest occupied molecular orbital (HOMO) to create holes is achieved by p-type doping, while the addition of electrons to the material's lowest unoccupied molecular orbital (LUMO) is achieved by n-type doping.\cite{Choi2020} Doping of organic materials is typically achieved by introducing ions, salts, or dopant molecules into the medium. Choi et al.~\cite{Choi2020} in their experimental study investigated electrochemical doping of P3HT using different anions, including BF$_4^-$, ClO$_4^-$, PF$_6^-$, Br$^-$, and TPB$^-$. They showed that while BF$_4^-$, ClO$_4^-$, and PF$_6^-$ lead to reversible doping, Br$^-$ and bulky TPB$^-$ induce irreversible doping, which enhances photocurrent and improves device performance. Experimental studies show that one of the most widely used p-type dopants for P3HT is F4TCNQ. In the study of P. Pingel et al.~\cite{Pingel2013} efficient charge transfer between P3HT and F4TCNQ was demonstrated, although only a small fraction of charge carriers contributed to electrical conduction due to strong carrier binding. Similarly, Duong et al.\cite{Duong2013} showed that doping efficiency depends strongly on dopant-polymer interaction, where the formation of P3HT:F4TCNQ charged complexes enhances conductivity, while dopant dissolution reduces doping effectiveness.

The effect of doping on P3HT has been examined in both experimental and numerical studies, revealing how dopants modify its electronic structure and improve its optoelectronic properties.\cite{Lei2011,Movla2023} Lei et al.~\cite{Lei2011} experimentally showed that a Si/P3HT hybrid solar cell exhibited a higher power conversion efficiency after exposure to oxygen, which induced p-type doping in P3HT, compared to the undoped case. Movla et al.\cite{Movla2023} investigated the effect of p- and n-type doping on P3HT:PCBM bulk heterojunction solar cells using drift–diffusion simulations. The study showed that optimum doping improves charge transport and device efficiency, while excessive doping screens the internal electric field and reduces performance. Both n-type and p-type doping have been shown to improve the performance of P3HT:PCBM photovoltaic cells by increasing charge-carrier concentration and charge carrier transport.\cite{Movla2023} Fernandes et al.~\cite{Fernandes2022} performed a DFT study on oxygen-induced degradation in P3HT and showed that $O_2$ introduces trap states in the band gap, contributing to p-type behavior. The study further revealed that both singlet and triplet oxygen interactions can occur, and a transition to singlet oxygen at short distances can trigger irreversible chemical degradation of the polymer. Recently, DFT calculations were combined with HD-VSFG spectroscopy to investigate metal/P3HT heterojunctions and it was shown that interfacial charge transfer strongly depends on the polymer’s regio-regularity.\cite{Ozcelik2020} The study found that increasing regio-randomness reduces electronic coupling and charge transfer by altering the electronic wave function, while also demonstrating a direct correlation between the computed charge transfer and the experimentally measured nonresonant HD-VSFG signals.

The second approach is the  formation of hybrid heterostructures that combine organic and inorganic layers.\cite{Li2016,mater2026interfacial,alidoust2026interface}  Hybrid materials can simultaneously enhance charge transport, optical  absorption, and interfacial charge transfer properties that  doping alone cannot achieve.\cite{Dutta2024} Aarnio et al.~\cite{aarnio2011spontaneous} demonstrated that the formation of a donor–acceptor heterojunction, such as in P3HT:PCBM ([6,6]-phenyl-C$_{61}$-butyric acid methyl ester) systems, can significantly enhance device efficiency compared to pristine P3HT. In this bulk heterojunction architecture, PCBM functions as an electron acceptor, facilitating efficient charge transfer from the P3HT donor. The resulting interpenetrating network increases the interfacial area available for exciton dissociation and establishes continuous transport pathways for both electrons and holes. Consequently, charge recombination is reduced, leading to a substantial improvement in overall device performance.\cite{aarnio2011spontaneous}  In an another study  Yu et al.\cite{Yu2010} experimentally investigated graphene-functionalized P3HT by covalently grafting P3HT onto graphene oxide. The study showed that strong electronic interactions between P3HT and graphene reduced the band gap and enhanced electron delocalization.

Unlike conventional doping, which typically operates at low dopant concentrations, surface functionalization with alkali metals and halogens can introduce substantial charge transfer by modifying the electronic structure of the host. DFT studies on monolayer MoS$_2$ have shown that adsorbed Li, Na, and K act as n-type donors while F, Cl, and Br induce p-type character through charge withdrawal.\cite{Ataca2011} Similarly, alkali metal adsorption on graphene and graphite has been shown to result in electron donation of 0.4-0.5~e per adatom to the substrate's $\pi$-bands, rendering the system metallic.\cite{Lugo2007} For halogens, van der Waals DFT calculations on graphene demonstrated that F$_2$ and Cl$_2$ molecules induce p-type charge transfer from graphene to the adsorbate, with increasing halogen concentration leading to conduction band formation.\cite{Rudenko2010} Halogen substitution on P3HT has been shown to reduce the gap and modify the optical and nonlinear properties of the polymer.\cite{Danladi2022} 

In this context monolayer carbon biphenylene network (CBPN), a recently discovered carbon analog defined by a periodic arrangement of four, six, and eight membered carbon rings, attracts attention.\cite{bafekry2021biphenylene,fan2021biphenylene,hou2023opening,luo2021first,xie2022effective} CBPN's lattice structure made of interconnecting square, hexagonal, and octagonal rings exposes a distinct atomic architecture compared to graphene's hexagonal ring arrangement, therefore producing fundamental variations in the electrical behavior of the material. Electronically, CBPN shows strong carrier mobility and conductivity in particular crystallographic orientations. This directional carrier transport makes CBPN a strong candidate for anisotropic electronic and thermoelectric devices.\cite{sargin2025ultrathin} These studies collectively motivate an investigation of alkali metal and halogen functionalization of the P3HT polymer, and investigating its hybrid compounds with metallic CBPN to establish a stable heterostructure which can be used in photovoltaic devices.

In this paper, we provide a systematic investigation of the electronic structure and charge-transfer characteristics of P3HT-CBPN based hybrid heterostructures, with particular emphasis on their potential for photovoltaic applications. We show that alkali metals and halogens induce distinct doping characteristics through electron donation and withdrawal, respectively, leading to n-type and p-type behavior. The resulting charge transfer and adsorption energetics depend on the functionalizing species and coverage, reflecting differences in the interactions between adsorbed atoms. We further demonstrate that heterostructure formation introduces additional charge-redistribution pathways, thereby modifying the interfacial charge-transfer behavior. In particular, we investigate the combined effects of atomic functionalization and heterostructure formation in P3HT/CBPN, providing insight into the interplay between adsorption, interfacial coupling, and electronic structure. These findings establish atomic functionalization and heterostructure engineering as complementary approaches for controlling the electronic and charge-transfer properties of P3HT-based materials.

\section{Results}
\subsection{Functionalization of P3HT}
We first focus on the structural, energetic, and electronic properties of alkali metal (Li, Na, K) and halogen (F, Cl) functionalized pure P3HT systems. The adsorption sites used throughout this work are defined in Fig.~\ref{fig:Fig1}, where the periodic structure of the P3HT monolayer with lattice parameters $a = 7.85$~\AA\ and $b = 16.18$~\AA\ is shown in Fig.~\ref{fig:Fig1}a, and the five adsorption sites are presented in Fig.~\ref{fig:Fig1}b. These sites include H-Hollow, TS (Top of S), SC (S–C Bridge), TC (Top of C), and CC (C–C Bridge). All functionalization configurations are constructed based on these adsorption sites.

\begin{figure*}
	\includegraphics[width=145mm]{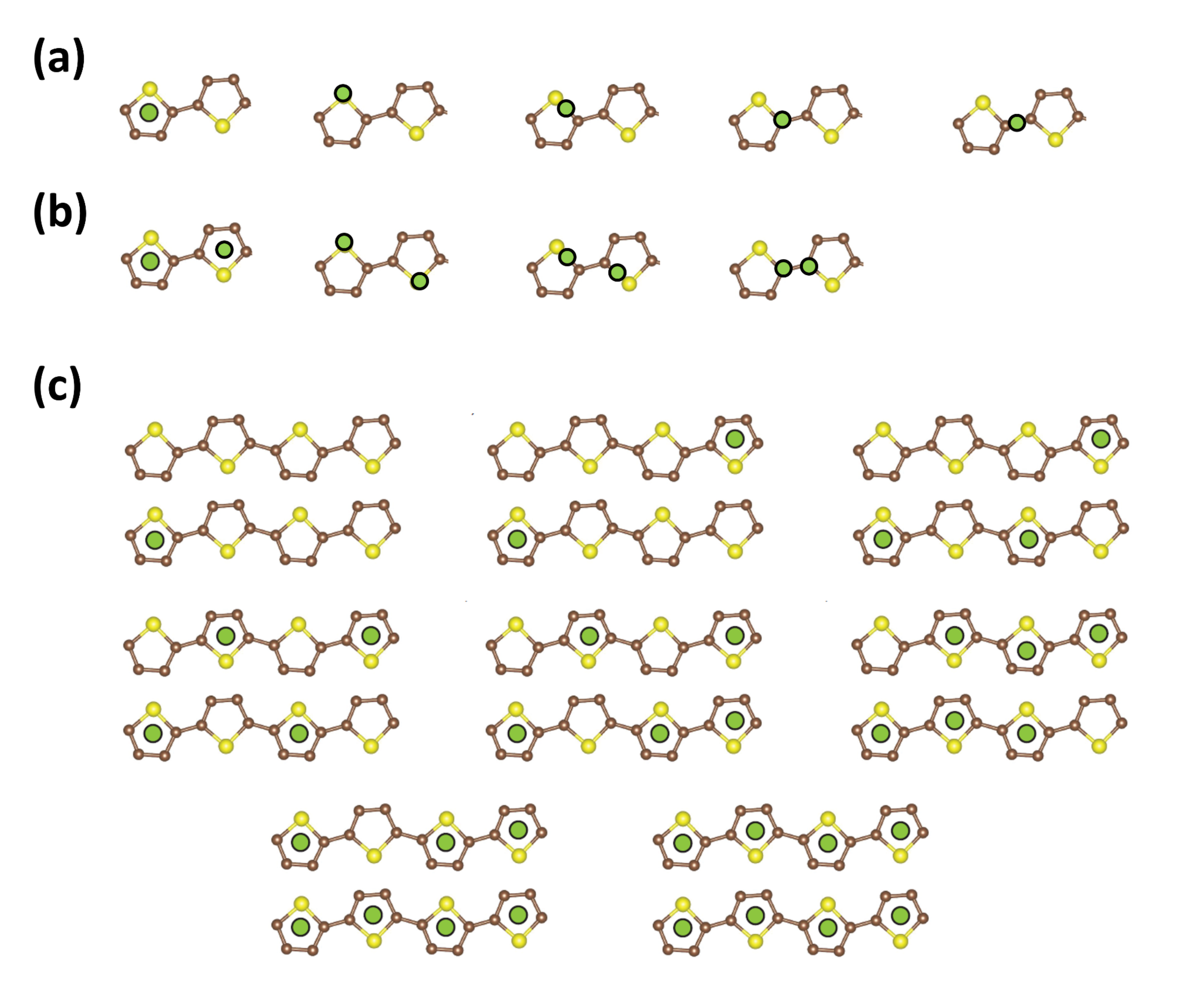}
	\caption{Functionalization sites for (a) single-, (b) double-, and (c) multi-atom configurations. Single- and double-atom configurations use the P3HT monolayer unit cell, while multi-atom configurations use a $2\times2$ supercell. For clarity, the hexyl side chains are omitted, and only the thiophene backbone is displayed.}
	\label{fig:SDM}
\end{figure*}

We consider single- and double-atom functionalization on the P3HT monolayer unit cell and multi-atom functionalization on a $2\times2$ supercell, as shown in Fig.~\ref{fig:SDM}. The systems are systematically analyzed to elucidate the effects of functionalizing atom type, adsorption site, and concentration on the electronic behavior of P3HT.

\textbf{Single-Atom Functionalization:} The pristine P3HT unit cell is used for single-atom functionalization (Fig. \ref{fig:SDM}a). Considering the five adsorption-site configurations for each of the five functionalizing atoms, a total of 25 calculations were performed. The most stable adsorption position (MSP) for each functionalizing system was then identified. The MSP labels correspond to the initial adsorption configurations prior to structural relaxation. After optimization, the atomic positions may deviate from their initial geometries; thus, all referenced labels denote the initial, rather than the relaxed, structures. The corresponding binding energy ($E_b$) for each MSP configuration was determined using the following expression:

\begin{equation}
	E_{b} = E_{\text{pristine}} + E_{\text{isolated atom}} - E_{\text{functionalized}}
\end{equation}

\begin{table}[htbp]
	\centering
	\caption{Adsorption properties of alkali metal (Li, Na, K) and halogen (F, Cl) functionalizing atoms on P3HT with a single adsorbed atom. The most stable position (MSP) refers to the energetically most favorable adsorption site among the five considered sites. The binding energy ($E_b$) reflects the adsorption strength, with larger positive values indicating stronger adsorption. The Bader charge transfer ($\Delta Q$) represents the net charge gained by the P3HT monolayer, where negative and positive values correspond to electron donation to (n-type) and withdrawal from (p-type) P3HT, respectively.}
	\label{tab:doped_p3ht}
	\begin{tabular}{l l c c}
		\hline
		\hline
		Atom  & MSP & $E_{b}$ (eV) & $\Delta Q$ (e) \\
		\hline
		\hline
		Li   & H   & 1.58 & $-$0.82 \\
		Na   & CC  & 0.63 & $-$0.62 \\
		K    & CC  & 0.79 & $-$0.62 \\
		F    & TC  & 2.83 & 0.55  \\
		Cl   & TS  & 1.54 & 0.57  \\
		\hline
	\end{tabular}
\end{table}

where $E_{\text{pristine}}$ represents the total energy of the optimized pristine P3HT structure, $E_{\text{functionalized}}$ denotes the total energy of the optimized functionalized P3HT system, and $E_{\text{isolated atom}}$ corresponds to the energy of the functionalizing atom calculated in an isolated simulation box. Following structural relaxation, the stability of each configuration was evaluated based on the $E_b$ values. In addition, Bader charge ($\Delta Q$) analysis was employed to characterize the nature of the interaction between the functionalizing atom and the P3HT monolayer. 
Table~\ref{tab:doped_p3ht} summarizes the MSP sites for each functionalizing atom, together with the corresponding $E_b$ and $\Delta Q$ values, where negative (positive) values in $\Delta Q$ indicate charge gained (donated) by the P3HT structure.

According to the $\Delta Q$ values in Table~\ref{tab:doped_p3ht}, alkali metal functionalization can be categorized as n-type, as these atoms donate charge to P3HT, whereas halogen functionalization is p-type, since these atoms extract charge from P3HT. The difference in preferred adsorption sites among alkali metals can be attributed to atomic size: the smaller Li atom occupies the Hollow site, while the larger Na and K atoms prefer the CC Bridge position. The Hollow site enables Li to interact simultaneously with multiple surrounding atoms of the aromatic ring, which may explain its higher charge transfer of 0.82~e compared to 0.62~e for Na and K, as well as its binding energy of 1.58~eV, which is considerably higher than those of Na (0.63~eV) and K (0.79~eV), and comparable to that of Cl (1.54~eV). Halogen functionalizing atoms exhibit generally stronger binding energies than alkali metals, which can be attributed to their higher electronegativity and the resulting stronger electrostatic interactions with the electron-rich $\pi$ system of P3HT. Despite this, halogens induce smaller charge transfers (0.55~e for F and 0.57~e for Cl) compared to Li (0.82~e), as their interaction is governed more by partial charge redistribution rather than full electron donation, whereas Li tends to donate nearly its entire valence electron to the P3HT framework.

\begin{figure*}[htbp]
	\centering
	\makebox[\textwidth][c]{\includegraphics[width=1.\linewidth]{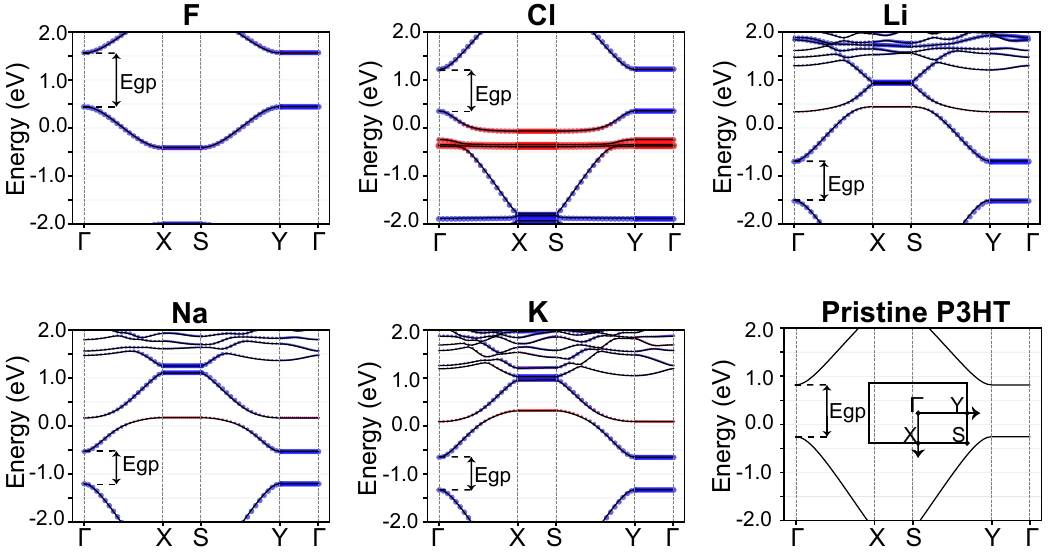}}
	\caption{Electronic band structure of pristine and functionalized P3HT: F, Cl, Li, Na, K functionalized, and pristine P3HT with the Brillouin zone scheme shown as an inset. Blue dots represent the P3HT contribution, red dots represent the functionalizing atom contribution, and black lines represent the total band structure. 
		$E_{gp}$ denotes the band gap of pristine P3HT shown for reference.}
	\label{fig:Fig2}
\end{figure*}

The band diagrams of functionalized and pristine P3HT are presented in Fig.~\ref{fig:Fig2}. In all functionalized cases, bands cross the Fermi level, indicating that P3HT becomes metallic at the investigated functionalization concentration. For F and Cl functionalization, the Fermi level moves down into the P3HT valence band (equivalently, the pristine band gap lies above $E_F$), consistent with p-type character arising from electron withdrawal from P3HT. In contrast, for Li, Na, and K functionalization, the Fermi level moves up into the P3HT conduction band (the pristine band gap lies below $E_F$), consistent with n-type character arising from electron donation to P3HT.

To gain insight into the effect of functionalizing atom concentration, the same calculations were performed using two functionalizing atoms per unit cell (Fig. \ref{fig:SDM}b). They were put in the symmetric position in each ring. Considering the four symmetry-equivalent adsorption-site configurations for each of the five functionalizing atoms, a total of 20 calculations were performed. Table~\ref{tab:two_atoms} presents the MSP configurations, along with their respective $E_b$ and $\Delta Q$ values. In contrast to the single-atom case, for halogens, fluorine accepts more electrons than chlorine, suggesting that fluorine functionalization is more sensitive to concentration, a valuable observation for subsequent analyses. For alkali metals, lithium remains the strongest electron donor. 

\begin{table}[htbp]
	\centering
	\caption{Adsorption properties of P3HT functionalized with two identical adsorbed atoms per unit cell. All abbreviations and sign conventions are as defined in Table~\ref{tab:doped_p3ht}.}
	\label{tab:two_atoms}
	\begin{tabular}{l l c c}
		\hline
		Atom  & MSP & $E_{b}$ (eV) & $\Delta Q$ (e) \\
		\hline
		Li   & H  & 2.52 & $-$1.23 \\
		Na   & H  & 1.61 & $-$0.74 \\
		K    & H  & 1.59 & $-$0.70 \\
		F    & TC & 5.42 & 1.13  \\
		Cl   & TS & 2.63 & 0.92  \\
		\hline
	\end{tabular}
\end{table}

\textbf{Multi-Atom Functionalization:} Building upon the insights gained from single- and double-atom functionalization, a more detailed analysis was conducted for multi-atom functionalization using a $2\times2$ P3HT supercell. Due to the large configurational space arising from the consideration of all five adsorption sites and multiple functionalizing atoms, the multi-atom analysis was limited to Li and F functionalization to reduce the computational cost. These atoms were selected based on their high binding energies ($E_b$) and pronounced concentration dependence observed in the previous calculations. In addition, as shown in Fig \ref{fig:SDM}c, only the Hollow adsorption site was considered for multi-atom functionalization. In this analysis, systems containing from one to eight functionalizing atoms were considered to investigate concentration effects.

\begin{figure*}[htbp]
	\centering
	\includegraphics[width=0.8\textwidth]{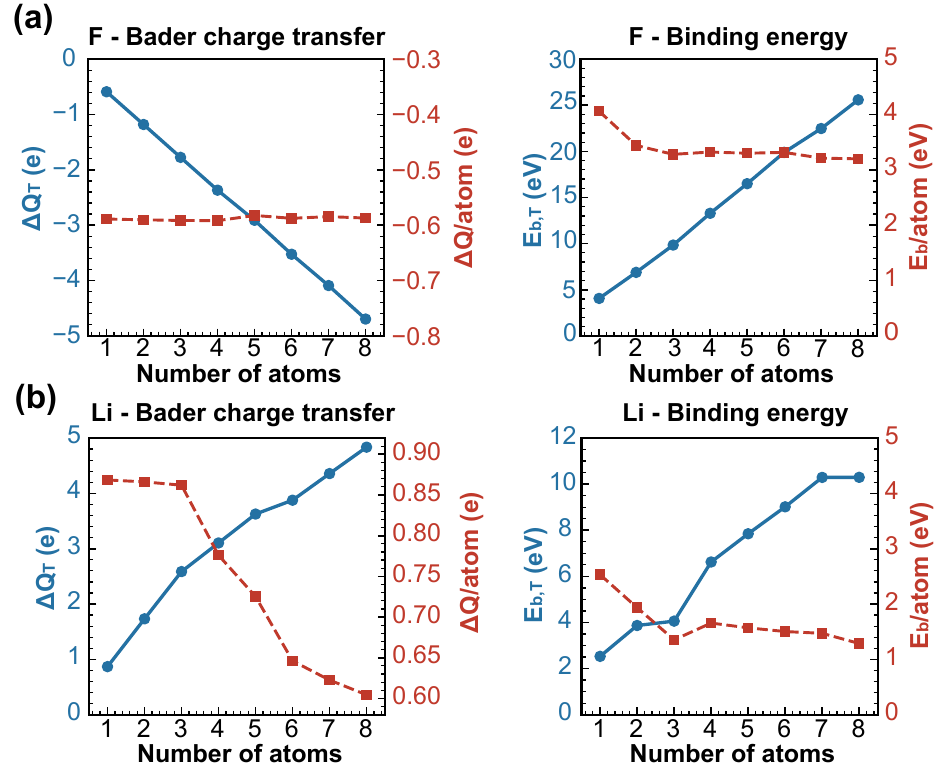}
	\caption{Bader charge transfer and binding energy of F (a) and Li (b) 
		functionalized $2\times2$ P3HT supercell as a function of the number of 
		functionalizing atoms (1--8). Blue circles (left axis) and red squares 
		(right axis) show total and per-atom quantities, respectively. Here,
		$\Delta Q$ denotes the net Bader charge of the functionalizing atoms
		(not of P3HT): positive values indicate electron donation from the atoms
		to P3HT (n-type, Li), and negative values indicate electron withdrawal
		from P3HT (p-type, F).}
	\label{fig:Fig4}
\end{figure*}

The concentration-dependent Bader charge transfer and binding energy results for F and Li functionalization with 1--8 functionalizing atoms are presenred in Fig.~\ref{fig:Fig4} For Li, the total charge transfer $\Delta Q_T$ to P3HT increases monotonically with the number of atoms, reaching 4.84~e at 8 atoms, confirming consistent n-type behavior across all concentrations. However, $\Delta Q$ 
per atom decreases significantly from 0.87~e at 1 atom to 
0.60~e at 8 atoms, indicating that as more Li atoms are introduced, each individual atom donates less charge. This reduction is attributed to inter-atom interactions: at higher concentrations, Li atoms begin to interact with each other rather than exclusively with P3HT, reducing the efficiency of individual charge donation. This is further supported by the $E_b$ per atom, which also decreases with concentration, dropping from 2.53~eV at 1 atom to 1.29~eV at 8 atoms, suggesting that additional Li atoms bind less favorably as the surface becomes more occupied.

For F, the behavior is markedly different. The $\Delta Q_T$  increases linearly with the number of atoms, and the $\Delta Q$ per atom remains nearly constant at approximately $-$0.59~e throughout the entire concentration range, indicating that each F atom extracts the same amount of charge from P3HT regardless of how many other F atoms are present. This uniform behavior suggests that F functionalizing atoms act independently with minimal inter-atom interaction, consistent with their localized electrostatic interaction with the P3HT backbone. Similarly, the total binding energy ($E_{b,T}$) increases linearly 
with the number of atoms, and the $E_b$ per atom stabilizes around 3.2--3.3~eV after an initial drop from 4.06~eV at 1 atom, indicating a consistent adsorption behavior at higher concentrations.

\subsection{Functionalization of CBPN/P3HT Heterostructure}
\begin{figure*}[htbp]
	\centering
	\includegraphics[width=\textwidth]{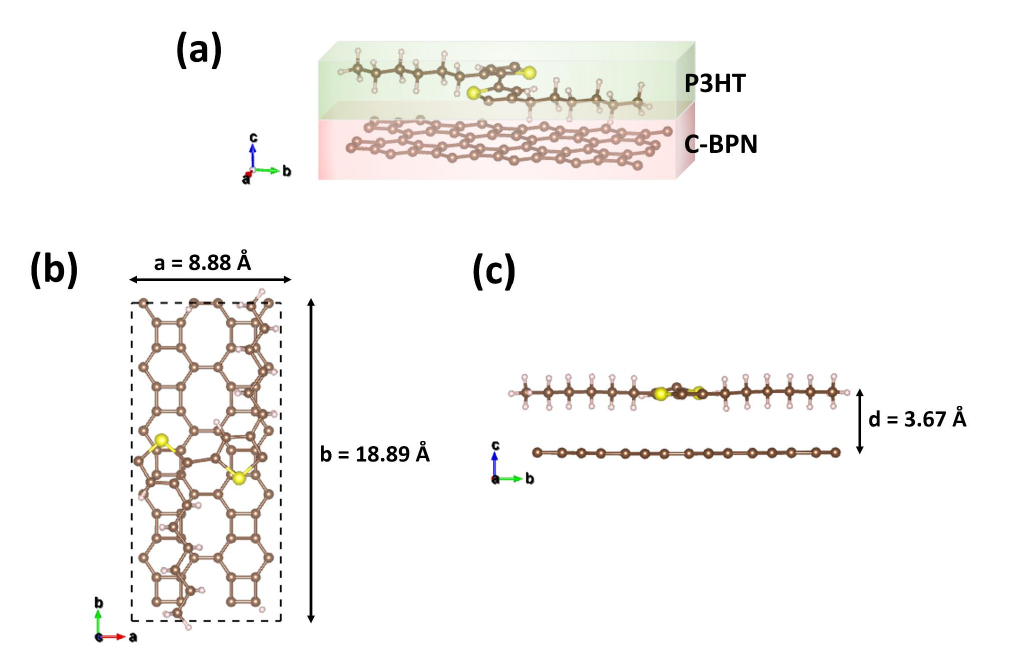}
	\caption{Structural characteristics of the P3HT/CBPN heterostructure: (a) perspective view; (b) top view highlighting the periodic unit cell (dashed outline) with lattice parameters $a = 8.88$~\AA\ and $b = 18.89$~\AA; (c) side view illustrating the interlayer distance of $d = 3.67$~\AA\ between the P3HT and CBPN layers. Atomic color scheme follows Fig.~\ref{fig:Fig1}.}
	\label{fig:Fig5}
\end{figure*}

The second part of the study focuses on the structural, energetic, and electronic properties of alkali-metal- and halogen-functionalized CBPN/P3HT heterostructures. The CBPN/P3HT heterostructure was investigated as an interface-engineering strategy to tailor the electronic properties of P3HT. The bilayer structure was constructed by placing a two-dimensional CBPN sheet beneath the P3HT layer, as shown in Fig.~\ref{fig:Fig5}. After full structural relaxation, the equilibrium interlayer separation was found to be 3.67~\AA. To enhance and tailor the interfacial properties, alkali-metal (Li, Na, K) and halogen (F, Cl) functionalizing atoms were introduced above the P3HT layer and structurally optimized. Table \ref{tab:hetero} summarizes the $E_b$ and $\Delta Q$ values for each functionalized system. In the pristine heterostructure, the $\Delta Q$ between the two layers is negligible, with essentially no net charge transfer between P3HT and the C--BPN layer, indicating a weak interfacial interaction dominated by van der Waals forces rather than covalent bonding or significant charge redistribution.

\begin{table}[htbp]
	\centering
	\caption{Binding energies and Bader charge transfer values for 
		P3HT/CBPN heterostructure functionalized with a single atom. 
		$E_b$ denotes the binding energy of the functionalizing atom on 
		the heterostructure. $\Delta Q_\mathrm{atom}$, $\Delta Q_\mathrm{CBPN}$, 
		and $\Delta Q_\mathrm{P3HT}$ represent the Bader charge transfer 
		on the functionalizing atom, CBPN layer, and P3HT layer, 
		respectively. Positive values indicate electron loss by the
		corresponding component, negative values indicate electron gain.
		The None row corresponds to the pristine heterostructure with 
		no functionalizing atom.}
	\begin{tabular}{l c c c c}
		\hline
		Atom & $E_b$ (eV) & $\Delta Q_\mathrm{atom}$ (e) & 
		$\Delta Q_\mathrm{CBPN}$ (e) & $\Delta Q_\mathrm{P3HT}$ (e) \\
		\hline
		None & --       & --       & $-$0.00 & 0.00  \\
		Li   & 2.18    & 0.87    & $-$0.30  & $-$0.58 \\
		Na   & 1.39    & 0.86    & $-$0.30  & $-$0.56 \\
		K    & 1.62    & 0.88    & $-$0.32  & $-$0.56 \\
		F    & 3.01    & $-$0.62 & 0.01     & 0.61   \\
		Cl   & 1.33    & $-$0.50 & 0.28     & 0.23   \\
		\hline
	\end{tabular}
	\label{tab:hetero}
\end{table}

With the introduction of functionalizing atoms, the charge distribution changes significantly compared to the pristine heterostructure. Alkali-metal functionalizing atoms donate electrons to the system, with the transferred charge accumulating primarily at P3HT, consistent with n-type behavior observed in the monolayer case. Notably, a substantial portion of the donated charge also redistributes to the C--BPN layer, demonstrating that the presence of the heterostructure interface enables charge transfer pathways not available in the monolayer system. Among alkali metals, lithium exhibits the highest binding energy of 2.18~eV and donates 0.87~e, while sodium and potassium show slightly lower binding energies of 1.39~eV and 1.62~eV, respectively, with comparable charge transfer values of 0.86--0.88~e.

Halogen functionalizing atoms withdraw electrons from the system, confirming p-type behavior. F withdraws 0.62~e, almost entirely from P3HT (0.61~e), with negligible charge redistribution to C--BPN (0.01~e), suggesting a highly localized interaction confined to the P3HT layer. Cl, in contrast, distributes its charge withdrawal more evenly between P3HT (0.23~e) and C--BPN (0.28~e), indicating a deeper interfacial interaction that extends into the C--BPN layer. F also exhibits a significantly higher binding energy of 3.01~eV compared to chlorine (1.33~eV), consistent with the monolayer results and attributable to fluorine's higher electronegativity.

\begin{figure*}[htbp]
	\centering
	\includegraphics[width=0.8\textwidth]{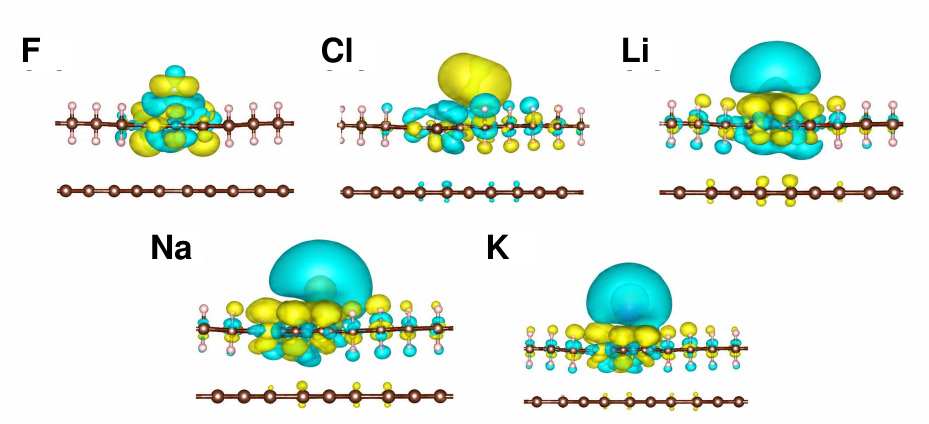}
	\caption{Charge-density difference for the P3HT/CBPN heterostructure with P3HT functionalized with (a) F, (b) Cl, (c) Li, (d) Na, and (e) K. Yellow and cyan regions represent electron accumulation and depletion, respectively, illustrating the charge redistribution induced by the functionalizing atoms at the P3HT/CBPN interface.}
	\label{fig:Fig6}
\end{figure*}

The charge-transfer trends obtained from the Bader charge analysis are further supported by the charge-difference analysis shown in Fig.~\ref{fig:Fig6}, calculated using following expression:

\begin{equation}
	\Delta \rho = \rho_{\text{X/P3HT/CBPN}} - \rho_{\text{P3HT/CBPN}} - \rho_{\text{X}}
	\label{eq:charge_diff}
\end{equation}
where $\rho_{\text{X/P3HT/CBPN}}$ is the charge density of the heterostructure functionalized with atom X, and $\rho_{\text{P3HT/CBPN}}$ and $\rho_{\text{X}}$ are the charge densities of the heterostructure and of the isolated functionalizing atom, respectively, calculated in the same geometry.

The corresponding charge-density redistribution patterns are consistent with electron donation by the alkali-metal functionalizing atoms and electron withdrawal by the halogen atoms, while also revealing the extent to which the transferred charge is redistributed between the P3HT and CBPN layers. This agreement between the Bader charge values and the spatial charge-difference distributions provides additional validation of the charge-transfer behavior discussed above.

\begin{figure*}[htbp]
	\centering
	\includegraphics[width=\textwidth]{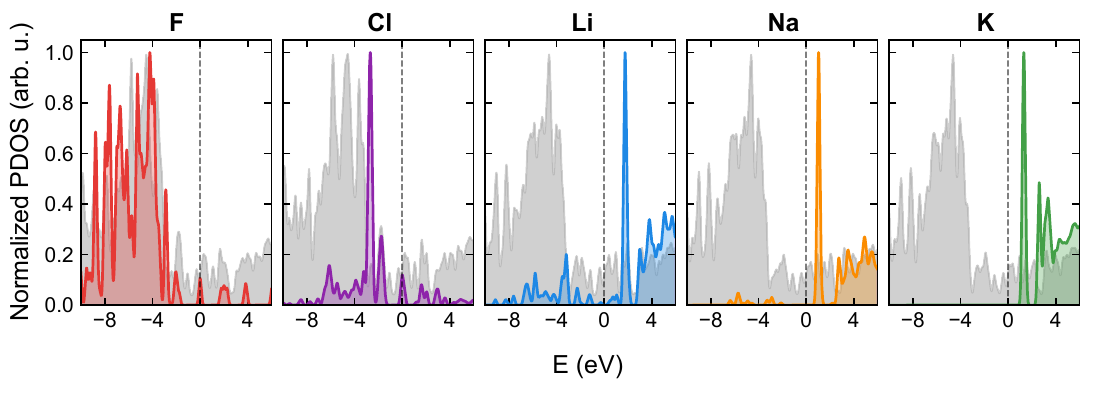}
	\caption{Projected density of states (PDOS) of the P3HT/CBPN heterostructure functionalized with a single F, Cl, Li, Na, and K atom. The gray shaded area represents the DOS of the functionalized heterostructure excluding the contribution of the functionalizing atom, while the colored lines show the atom-projected DOS of the functionalizing atom itself. Each curve is normalized to its own maximum. The Fermi level is set to zero and indicated by the dashed vertical line.}
	\label{fig:Fig7}
\end{figure*}

To further understand the electronic effects of functionalization on the heterostructure, the projected density of states (PDOS) was calculated for each functionalized system, as shown in Fig.~\ref{fig:Fig7}. The gray shaded area represents the DOS of the functionalized heterostructure excluding the contribution of the functionalizing atom, providing a background reference for the P3HT/CBPN electronic structure. The colored lines show the atom-projected DOS of each functionalizing atom. Each curve is normalized to its own maximum; therefore, the figure compares the energy positions of the states rather than their absolute magnitudes.

For halogen functionalizing atoms, the PDOS lies predominantly below the Fermi level, indicating that the halogen-derived states reside within the valence band of the heterostructure. The F states are spread over a broad energy range deep in the valence band and overlap strongly with the heterostructure states, whereas Cl shows a sharp, localized peak closer to the Fermi level. This is consistent with the high electronegativity of halogens, which stabilizes their electronic states at low energies. The weak halogen contribution at the Fermi level suggests that the p-type character induced by halogens arises mainly from charge withdrawal rather than from direct state hybridization at the Fermi level.

For alkali metal functionalizing atoms, sharp atom-projected peaks appear slightly above the Fermi level. Because these alkali-derived states lie above the Fermi level, they are largely unoccupied, indicating that the valence electron of the alkali atom has been transferred to the heterostructure. This is consistent with the near-complete ionization obtained from the Bader analysis (Table~\ref{tab:hetero}) and with the n-type character of alkali metal functionalization.

\section{Conclusion}
In conclusion, we show that alkali metals and halogens induce distinctly different electronic behavior in P3HT. Alkali metals act as electron donors, producing n-type character through charge transfer to the polymer, whereas halogens withdraw electrons and induce p-type behavior. Among the investigated atoms, Li exhibited the strongest alkali metal interaction with P3HT due to its smaller atomic size and stronger adsorption, while F showed the strongest halogen binding. Band structure analysis revealed that functionalization shifts the Fermi level and renders P3HT metallic at the investigated concentrations, confirming the strong influence of functionalizing atoms on the electronic structure. Multi-atom functionalization further revealed concentration-dependent trends. For Li functionalization, the total transferred charge increased with concentration, while the charge transfer and binding energy per atom decreased, indicating increasing inter-atom interactions at higher coverages. In contrast, F functionalization displayed nearly concentration-independent charge transfer and stable adsorption behavior, suggesting weak interactions between neighboring F atoms and localized charge-withdrawal characteristics. Functionalization of the P3HT/CBPN heterostructure demonstrated that heterostructure formation introduces additional charge redistribution pathways not present in monolayer P3HT. Alkali metals transferred charge primarily to P3HT, with a substantial fraction redistributed to the CBPN layer, whereas fluorine-induced charge transfer remained highly localized on P3HT. Projected density of states analysis showed largely unoccupied alkali-derived states above the Fermi level, consistent with near-complete ionization of the alkali atoms, and halogen-derived states within the valence band, supporting the observed n-type and p-type behavior.

Overall, the present results demonstrate that alkali metal and halogen functionalization, combined with heterostructure engineering, provides an effective route for tailoring the electronic and interfacial properties of P3HT. The atomistic insights obtained in this work may contribute to the design of conjugated polymer-based materials with tunable charge-transfer characteristics for future optoelectronic and photovoltaic applications.

\section*{Computational Details}
All first-principles calculations were performed using the Vienna  Ab initio Simulation Package (VASP).\cite{Kresse1996} The  exchange-correlation energy was treated within the generalized 
gradient approximation (GGA) using the Perdew--Burke--Ernzerhof (PBE) functional,\cite{Perdew1996} and electron--ion interactions were described using the projector-augmented wave (PAW) method.\cite{Blochl1994} A plane-wave basis set with an energy 
cutoff of 520~eV was used for all calculations. Electronic self-consistency was achieved when the total energy change between successive steps fell below $10^{-5}$~eV. Gaussian smearing with a width of  0.05 eV was applied. A vacuum spacing of 15~\AA\ was introduced along the non-periodic direction to avoid spurious interactions between periodic images. Structural relaxations were carried out using the conjugate gradient algorithm, until the residual forces on all atoms fell below $10^{-2}$~eV/\AA. The Brillouin zone was sampled using a $3\times3\times1$ Monkhorst--Pack $k$-point mesh for all relaxation calculations. Electronic band structures were computed non-self-consistently using the preconverged charge density, along the high-symmetry path in the first Brillouin zone. For the CBPN/P3HT heterostructure, long-range van der Waals interactions were included through the DFT-D3 correction.\cite{Grimme2010} The projected density of states (PDOS) was computed using a denser $11\times11\times1$ Monkhorst--Pack $k$-point mesh.

\clearpage
\newpage

\bibliographystyle{unsrt}

\bibliography{references.bib}

@article{alidoust2026interface,
  title={Interface modeling of perovskite/polymer heterostructures for enhanced charge-transfer efficiency in hybrid photovoltaic materials},
  author={Alidoust, Somayyeh and {\"O}z{\c{c}}elik, V. O.},
  journal={ACS Applied Energy Materials},
  volume={9},
  number={8},
  pages={4722--4730},
  year={2026},
  publisher={ACS Publications}
}

@article{mater2026interfacial,
  title={Interfacial electronic structure modulation in ultrathin polymer graphene heterostructures},
  author={Mater, Yosra and Demirci, Salih and {\"O}z{\c{c}}elik, V. O.},
  journal={Applied Surface Science},
  pages={168081},
  year={2026},
  publisher={Elsevier}
}

@article{sargin2025ultrathin,
  title={Ultrathin carbon biphenylene network as an anisotropic thermoelectric material with high temperature stability under mechanical strain},
  author={Sargin, G{\"o}zde {\"O}zbal and Demirci, Salih and Gong, Kai and {\"O}z{\c{c}}elik, V. O.},
  journal={Physical Review Materials},
  volume={9},
  number={2},
  pages={024003},
  year={2025},
  publisher={APS}
}

@article{xie2022effective,
  title={Effective regulation of the electronic properties of a biphenylene network by hydrogenation and halogenation},
  author={Xie, Yunhao and Chen, Liang and Xu, Jing and Liu, Wei},
  journal={RSC advances},
  volume={12},
  number={31},
  pages={20088--20095},
  year={2022},
  publisher={Royal Society of Chemistry}
}

@article{luo2021first,
  title={A first principles investigation on the structural, mechanical, electronic, and catalytic properties of biphenylene},
  author={Luo, Yi and Ren, Chongdan and Xu, Yujing and Yu, Jin and Wang, Sake and Sun, Minglei},
  journal={Scientific reports},
  volume={11},
  number={1},
  pages={19008},
  year={2021},
  publisher={Nature Publishing Group UK London}
}

@article{hou2023opening,
  title={Opening a band gap in biphenylene monolayer via strain: A first-principles study},
  author={Hou, Yinlong and Ren, Kai and Wei, Yu and Yang, Dan and Cui, Zhen and Wang, Ke},
  journal={Molecules},
  volume={28},
  number={10},
  pages={4178},
  year={2023},
  publisher={MDPI}
}

@article{fan2021biphenylene,
  title={Biphenylene network: A nonbenzenoid carbon allotrope},
  author={Fan, Qitang and Yan, Linghao and Tripp, Matthias W and Krej{\v{c}}{\'\i}, Ond{\v{r}}ej and Dimosthenous, Stavrina and Kachel, Stefan R and Chen, 
  Mengyi and Foster, Adam S and Koert, Ulrich and Liljeroth, Peter and others},
  journal={Science},
  volume={372},
  number={6544},
  pages={852--856},
  year={2021},
  publisher={American Association for the Advancement of Science}
}

@article{bafekry2021biphenylene,
  title={Biphenylene monolayer as a two-dimensional nonbenzenoid carbon allotrope: a first-principles study},
  author={Bafekry, A and Faraji, M and Fadlallah, MM and Jappor, HR and Karbasizadeh, S and Ghergherehchi, M and Gogova, D},
  journal={Journal of Physics: Condensed Matter},
  volume={34},
  number={1},
  pages={015001},
  year={2021},
  publisher={IOP Publishing}
}

@article{Berger2018,
  author    = {Berger, P. R. and Kim, M.},
  title     = {Polymer solar cells: P3HT:PCBM and beyond},
  journal   = {Journal of Renewable and Sustainable Energy},
  year      = {2018},
  volume    = {10},
  number    = {1},
  pages     = {013508},
  doi       = {10.1063/1.5012992}
}

@article{Nawaz2017,
  author    = {Nawaz, A. and Kumar, A. and Hümmelgen, I. A.},
  title     = {Ultra-high mobility in defect-free poly(3-hexylthiophene-2,5-diyl) field-effect transistors through supra-molecular alignment},
  journal   = {Organic Electronics},
  year      = {2017},
  volume    = {51},
  pages     = {94--102},
  doi       = {10.1016/j.orgel.2017.08.032}
}

@article{Liu2011,
  author    = {Liu, T. and Cheung, D. L. and Troisi, A.},
  title     = {Structural variability and dynamics of the P3HT/PCBM interface and its effects on the electronic structure and the charge-transfer rates in solar cells},
  journal   = {Physical Chemistry Chemical Physics},
  year      = {2011},
  volume    = {13},
  number    = {48},
  pages     = {21461},
  doi       = {10.1039/c1cp23084k}
}

@article{aarnio2011spontaneous,
  title={Spontaneous charge transfer and dipole formation at the interface between P3HT and PCBM},
  author={Aarnio, Harri and Sehati, Parisa and Braun, Slawomir and Nyman, Mathias and de Jong, Michel P and Fahlman, Mats and {\"O}sterbacka, Ronald},
  journal={Advanced Energy Materials},
  volume={1},
  number={5},
  pages={792--797},
  year={2011},
  publisher={Wiley Online Library}
}

@article{Choi2020,
  author    = {Choi, W. T. and Bard, A. J.},
  title     = {Doping of the semiconducting polymer poly(3-hexylthiophene) (P3HT) in organic photoelectrochemical cells},
  journal   = {The Journal of Physical Chemistry C},
  year      = {2020},
  volume    = {124},
  number    = {6},
  pages     = {3439--3447},
  doi       = {10.1021/acs.jpcc.9b09735}
}

@article{Movla2023,
  author    = {Movla, H. and Shahalizad, A. and Asgari, A.},
  title     = {A numerical study on the relationship between the doping and performance in P3HT:PCBM organic bulk heterojunction solar cells},
  journal   = {Scientific Reports},
  year      = {2023},
  volume    = {13},
  number    = {1},
  pages     = {2031},
  doi       = {10.1038/s41598-023-29291-8}
}

@article{Pingel2013,
  author    = {Pingel, P. and Neher, D.},
  title     = {Comprehensive picture of p-type doping of P3HT with the molecular acceptor F4TCNQ},
  journal   = {Physical Review B},
  year      = {2013},
  volume    = {87},
  number    = {11},
  pages     = {115209},
  doi       = {10.1103/PhysRevB.87.115209}
}

@article{Lei2011,
  author    = {Lei, X. and Zhang, F. and Song, T. and Sun, B.},
  title     = {P-type doping effect on the performance of organic-inorganic hybrid solar cells},
  journal   = {Applied Physics Letters},
  year      = {2011},
  volume    = {99},
  number    = {23},
  pages     = {233305},
  doi       = {10.1063/1.3669393}
}

@article{Duong2013,
  author    = {Duong, D. T. and Wang, C. and Antono, E. and Toney, M. F. and Salleo, A.},
  title     = {The chemical and structural origin of efficient p-type doping in P3HT},
  journal   = {Organic Electronics},
  year      = {2013},
  volume    = {14},
  number    = {5},
  pages     = {1330--1336},
  doi       = {10.1016/j.orgel.2013.02.028}
}

@article{Li2016,
  author    = {Li, M.-Y. and Chen, C.-H. and Shi, Y. and Li, L.-J.},
  title     = {Heterostructures based on two-dimensional layered materials and their potential applications},
  journal   = {Materials Today},
  volume    = {19},
  number    = {6},
  pages     = {322--335},
  year      = {2016},
  doi       = {10.1016/j.mattod.2015.12.003}
}

@article{Dutta2024,
  author    = {Dutta, T. and Yadav, N. and Wu, Y. and Cheng, G. J. and Liang, X. and Ramakrishna, S. and Sbai, A. and Gupta, R. and Mondal, A. and Hongyu, Z. and Yadav, A.},
  title     = {Electronic properties of 2D materials and their junctions},
  journal   = {Nano Materials Science},
  volume    = {6},
  pages     = {1--23},
  year      = {2024},
  doi       = {10.1016/j.nanoms.2023.12.001}
}

@article{Yu2010,
  author    = {Yu, D. and Yang, Y. and Durstock, M. and Baek, J.-B. and Dai, L.},
  title     = {Soluble P3HT-grafted graphene for efficient bilayer heterojunction photovoltaic devices},
  journal   = {ACS Nano},
  volume    = {4},
  number    = {10},
  pages     = {5633--5640},
  year      = {2010},
  doi       = {10.1021/nn101671t}
}

@article{Fernandes2022,
  author    = {Fernandes, M. and Wrasse, E. O. and Kawata Koyama, C. J. and Günther, F. S. and Coutinho, D. J.},
  title     = {Unrevealing the interaction between O$_2$ molecules and poly(3-hexylthiophene-2,5-diyl) (P3HT)},
  journal   = {RSC Advances},
  year      = {2022},
  volume    = {12},
  number    = {29},
  pages     = {18578--18584},
  doi       = {10.1039/D2RA02969C}
}

@article{Ozcelik2020,
  author    = {{\"O}z{\c{c}}elik, V. O. and Li, Y. and Xiong, W. and Paesani, F.},
  title     = {Modeling spontaneous charge transfer at metal/organic hybrid heterostructures},
  journal   = {The Journal of Physical Chemistry C},
  year      = {2020},
  volume    = {124},
  number    = {8},
  pages     = {4802--4809},
  doi       = {10.1021/acs.jpcc.9b10055}
}

@inproceedings{dambhare2021solar,
  title={Solar photovoltaic technology: A review of different types of solar cells and its future trends},
  author={Dambhare, Mugdha V and Butey, Bhavana and Moharil, SV},
  booktitle={Journal of Physics: Conference Series},
  volume={1913},
  number={1},
  pages={012053},
  year={2021},
  organization={IOP Publishing}
}

@article{fratini2020charge,
  title={Charge transport in high-mobility conjugated polymers and molecular semiconductors},
  author={Fratini, Simone and Nikolka, Mark and Salleo, Alberto and Schweicher, Guillaume and Sirringhaus, Henning},
  journal={Nature materials},
  volume={19},
  number={5},
  pages={491--502},
  year={2020},
  publisher={Nature Publishing Group UK London}
}

@article{Ataca2011,
  author  = {Ataca, C. and Ak\"{u}rk, E. and Ciraci, S.},
  title   = {Atomistic simulation of the electronic states of adatoms in monolayer {MoS$_2$}},
  journal = {Physical Review B},
  volume  = {85},
  pages   = {205428},
  year    = {2012}
}

@article{Lugo2007,
  author  = {Lugo-Solis, A. and Vasiliev, I.},
  title   = {Density functional study of alkali metal atoms and monolayers on graphite (0001)},
  journal = {Physical Review B},
  volume  = {76},
  pages   = {235431},
  year    = {2007}
}

@article{Rudenko2010,
  author  = {Rudenko, A. N. and Keil, F. J. and Katsnelson, M. I. and Lichtenstein, A. I.},
  title   = {Adsorption of diatomic halogen molecules on graphene: A van der {Waals} density functional study},
  journal = {Physical Review B},
  volume  = {82},
  pages   = {035427},
  year    = {2010}
}

@article{Danladi2022,
  author  = {Danladi, E. and others},
  title   = {Effects of mono-halogen substitution on the electronic and nonlinear optical properties of {P3HT}},
  journal = {Journal of Energy Research and Reviews},
  year    = {2022}
}

@article{Kresse1996,
  author  = {Kresse, G. and Furthm{\"u}ller, J.},
  title   = {Efficient iterative schemes for ab initio total-energy
             calculations using a plane-wave basis set},
  journal = {Physical Review B},
  volume  = {54},
  pages   = {11169--11186},
  year    = {1996}
}

@article{Perdew1996,
  author  = {Perdew, J. P. and Burke, K. and Ernzerhof, M.},
  title   = {Generalized gradient approximation made simple},
  journal = {Physical Review Letters},
  volume  = {77},
  pages   = {3865--3868},
  year    = {1996}
}

@article{Blochl1994,
  author  = {Bl{\"o}chl, P. E.},
  title   = {Projector augmented-wave method},
  journal = {Physical Review B},
  volume  = {50},
  pages   = {17953--17979},
  year    = {1994}
}

@article{Grimme2010,
  author  = {Grimme, S. and Antony, J. and Ehrlich, S. and Krieg, H.},
  title   = {A consistent and accurate ab initio parametrization of
             density functional dispersion correction ({DFT-D}) for
             the 94 elements {H--Pu}},
  journal = {Journal of Chemical Physics},
  volume  = {132},
  pages   = {154104},
  year    = {2010}
}

@misc{NREL,
  author       = {{National Renewable Energy Laboratory (NREL)}},
  title        = {Interactive Best Research-Cell Efficiency Chart},
  year         = {2026},
  url          = {https://www.nrel.gov/pv/interactive-cell-efficiency.html},
  note         = {Accessed: 2026-05-07}
}

@Article{en15051823,
AUTHOR = {Marques Lameirinhas, Ricardo A. and Torres, João Paulo N. and de Melo Cunha, João P.},
TITLE = {A Photovoltaic Technology Review: History, Fundamentals and Applications},
JOURNAL = {Energies},
VOLUME = {15},
YEAR = {2022},
NUMBER = {5},
ARTICLE-NUMBER = {1823},
URL = {https://www.mdpi.com/1996-1073/15/5/1823},
ISSN = {1996-1073},
DOI = {10.3390/en15051823}
}

@ARTICLE{Philipps2014,
       author = {{Philipps}, Simon P. and {Bett}, Andreas W.},
        title = "{III-V Multi-junction solar cells and concentrating photovoltaic (CPV) systems}",
      journal = {Advanced Optical Technologies},
         year = 2014,
        month = dec,
       volume = {3},
       number = {5-6},
        pages = {469-478},
          doi = {10.1515/aot-2014-0051},
       adsurl = {https://ui.adsabs.harvard.edu/abs/2014AdOT....3..469P}
}

@article{10.1039/c4cs00227j,
    author = {Mazzio, Katherine A. and Luscombe, Christine K.},
    title = {The future of organic photovoltaics},
    journal = {Chemical Society Reviews},
    volume = {44},
    number = {1},
    pages = {78-90},
    year = {2015},
    month = {01},
    issn = {0306-0012},
    doi = {10.1039/c4cs00227j},
    url = {https://doi.org/10.1039/c4cs00227j},
    eprint = {https://pubs.rsc.org/cs/article-pdf/44/1/78/3572003/c4cs00227j.pdf},
}


\end{document}